\documentclass[11pt, a4paper]{article}
\usepackage[absolute]{textpos}
\usepackage[top=3cm,bottom=3cm,left=2cm,right=2cm]{geometry}
\usepackage{amsmath,amssymb,mathtools,dsfont,emptypage,graphicx,dcolumn,bm,booktabs,colortbl,collcell,enumerate,float,verbatim,multirow,xparse,slashed,mathrsfs,color}
\usepackage{cite}
\usepackage{braket}
\usepackage{tabularx}
\usepackage{multirow}
\usepackage{graphicx}
\usepackage{subcaption}
\usepackage{appendix}
\usepackage{xcolor}
\usepackage{pifont}
\usepackage[labelfont=bf, labelsep=period]{caption}
\usepackage{multirow}
\usepackage{here}
\usepackage{physics}
\usepackage[T1]{fontenc}
\usepackage{siunitx}

\usepackage{float}

\usepackage[compat=1.1.0]{tikz-feynman}
\usepackage{contour}%FeynamnDiagrams e contorni

\usepackage{tikz}
\usetikzlibrary{arrows.meta,decorations.pathreplacing,patterns}
\usepackage[colorlinks=true,urlcolor=blue,linkcolor=black,citecolor=blue]{hyperref}

\usepackage{tikz}

\AddToHookNext{shipout/foreground}{%
  \begin{tikzpicture}[remember picture,overlay]
    \node[anchor=north east,inner sep=0pt]
      at ([xshift=-20mm,yshift=-12mm]current page.north east)
      {\normalfont TU-1335};
  \end{tikzpicture}%
}

\begin{document}

\begin{center}
{\bf\Large A Fixed-Target Neutrino Experiment with Muon Accelerators: \\
Probing GeV-Scale Heavy Neutral Leptons} \\
[5mm]
\renewcommand*{\thefootnote}{\fnsymbol{footnote}}
Kensuke Akita$^{a,b}$\footnote{\href{kensuke.akita.e2@tohoku.ac.jp}{\tt kensuke.akita.e2@tohoku.ac.jp}} and Tatsuya Yokoyama$^{b}$\footnote{\href{mailto:tyokoyama@hep-th.phys.s.u-tokyo.ac.jp}{\tt tyokoyama@hep-th.phys.s.u-tokyo.ac.jp}}\\
\vspace{2mm}
$^{a}$\,{\it Department of Physics, Tohoku University, Sendai, Miyagi 980-8578, Japan}\\
 $^{b}$\,{\it Department of Physics, University of Tokyo, Bunkyo-ku, Tokyo 113--0033, Japan}
\end{center}

\begin{abstract}
Muon decays in a muon collider or accelerator would produce an intense and collimated high-energy neutrino flux, and a forward neutrino detector can probe it.
We study several configurations for this experiment to probe GeV-scale heavy neutral leptons (HNLs).
HNLs are produced in a long, transversely narrow, and dense fixed target such as lead in front of the detector when the highly collimated neutrino flux interacts with the target. In the HNL decay region, we consider an evacuated decay volume to suppress background from neutrino scattering. 
We find that some setups could achieve strong sensitivities to HNLs complementary to and beyond those of the current and proposed experiments. Beyond collider facilities, we consider a dedicated high-energy neutrino factory with a muon ring featuring a long straight section and relaxed muon cooling requirements, providing a higher-intensity neutrino beam and further opportunities to probe HNLs.  
\end{abstract}

%\tableofcontents

\renewcommand*{\thefootnote}{\arabic{footnote}}
\setcounter{footnote}{0}

\section{Introduction}

A high-energy muon collider (MuC) is a compelling option for advancing the energy frontier in particle physics \cite{AlAli:2021let,Black:2022cth,Adolphsen:2022ibf,MuonCollider:2022nsa,Hamada:2022mua,Accettura:2023ked,InternationalMuonCollider:2024jyv,InternationalMuonCollider:2025sys}. The large muon mass suppresses synchrotron-radiation losses relative to electrons, enabling circular lepton colliders at higher multi-TeV energies. Collisions between elementary particles offer a precise initial state. These features support precision measurements of the Higgs sector and electroweak symmetry breaking, as well as direct searches for new particles.

Muon decays in a MuC would also provide an intense and collimated beam of TeV neutrinos \cite{InternationalMuonCollider:2025sys,Delahaye:2018yfq,Choi:2026yzw,Burk:2026fox}, enabling precision neutrino measurements \cite{Geer:1997iz,King:1997dx,Harris:1997xi,Harris:1997xj,Quigg:1997uk,King:1999kx,Bigi:2001xb,Mangano:2001mj,deGouvea:2006hfo,Huber:2014nga,deGouvea:2025zfq} and searches for new weakly coupled particles \cite{Adhikary:2024tvl,Liu:2024ywd,Kamp:2025yzq,Kling:2025zsb,Marzocca:2025inb} in detectors located downstream of the collider. The neutrino beam is also relevant to neutrino radiation hazards in the operation of the collider \cite{King:1999ja,Mokhov:2000gt} and to neutrino interactions in the main detector \cite{Bojorquez-Lopez:2024bsr}. 
Compared with the neutrino beam at the LHC forward detectors \cite{FASER:2019dxq,SNDLHC:2022ihg,Feng:2022inv,Adhikary:2024nlv}, MuC neutrinos offer a different flavor composition, a more precisely predicted flux, and potentially much higher intensity.
Related to a MuC, some proposals also exploit muon beams and their decay products \cite{Cesarotti:2022ttv,Cesarotti:2023sje,Batell:2024cdl,Klest:2025cnd,Das:2026eyy,Davoudiasl:2024fiz,Sakaki:2026rxj,Denton:2024glz,Kitano:2024kdv,Denton:2025kvy,Bigaran:2026qms}.

Beyond collider-based facilities, a dedicated high-energy neutrino factory with a muon storage ring featuring long straight sections and relaxed muon cooling requirements could further enhance the available neutrino beam. Such a facility could open further opportunities for precision neutrino measurements and searches for new physics.

Heavy neutral leptons (HNLs) are well-motivated targets for such a neutrino facility since they can be produced by neutrino scattering. HNLs are among the simplest extensions of the Standard Model (SM) that can explain neutrino masses through the seesaw mechanism \cite{Minkowski:1977sc,Yanagida:1979as,Gell-Mann:1979vob,Gell-Mann:1979ijt,Mohapatra:1979ia,Schechter:1980gr} and the baryon asymmetry of the Universe \cite{Fukugita:1986hr,Akhmedov:1998qx,Asaka:2005an,Asaka:2005pn,Drewes:2016jae,Klaric:2021cpi,Klaric:2020phc,Drewes:2021nqr}. 
In the future, a broad experimental program will search for GeV-scale HNLs since they can be produced in experiments and remain sufficiently long lived to produce displaced signatures by their decays \cite{Blondel:2014bra,Antusch:2016vyf,Drewes:2022rsk,Bellagamba:2025xpd,deBlas:2025gyz,SHiP:2018xqw,Ovchynnikov:2023cry,Albanese:2878604,Berryman:2019dme,Ballett:2019bgd,Coloma:2020lgy,Breitbach:2021gvv}. 

In this work, we investigate a fixed-target experiment using forward neutrinos from a muon accelerator to search for GeV-scale HNLs.  A neutrino beam is produced by muon decays in the straight section of the muon ring. Collimated HNLs are produced by neutrino scattering with a long, transversely narrow, and dense target such as lead and may subsequently decay in a decay volume, and a detector measures the produced visible particles. HNL production through neutrino scattering with a natural rock target has been explored for a forward neutrino detector at the LHC \cite{Kamp:2025phs} and at a 10 TeV muon collider \cite{Choi:2026yzw}. We compare this work with these earlier studies in Appendix~\ref{app:comparison}.

A key issue is how to distinguish signals by HNL decays from background produced by the standard neutrino scattering. To achieve this distinction, we consider a vacuum vessel as a decay volume, where HNLs can decay while background from neutrino scattering is strongly suppressed. Long-lived neutral hadrons, which cannot be vetoed in front of the decay volume, may decay in the evacuated decay volume, but this background could be eliminated by invariant mass reconstruction. This configuration is inspired by NA62 \cite{NA62:2017rwk}, SHiP \cite{Alekhin:2015byh}, and other fixed-target experiments \cite{Cesarotti:2022ttv,FASER:2023tle,Bjorken:2009mm,Essig:2010gu,Kanemura:2015cxa,Chen:2017awl,Sakaki:2020mqb,Asai:2021ehn,Sieber:2021fue,Nojiri:2022xqn,Giffin:2022rei}.

We present the projected reach of several configurations for a 10 TeV MuC and for a dedicated high-energy neutrino factory, which could achieve sensitivities to GeV-scale HNLs complementary to and beyond those of the current and planned experiments.

The rest of this paper is organized as follows. In Section~\ref{sec:experimental_setup}, we describe the experimental setup. In Section \ref{sec:HNL}, we introduce the HNL model and the calculation of the expected signal events. In Section \ref{sec:BG}, we discuss possible backgrounds and strategies for their suppression. In Section \ref{sec:results}, we present the projected sensitivities to GeV-scale HNLs for several experimental configurations. Section \ref{sec:conclusion} is devoted to our conclusions.

\section{Experimental setup}
\label{sec:experimental_setup}

%%%%%%%%%%%%%%%%%%%%%%%%%%%%%%%%%%%%%%%%%%%%%%%%%%%%%%%%
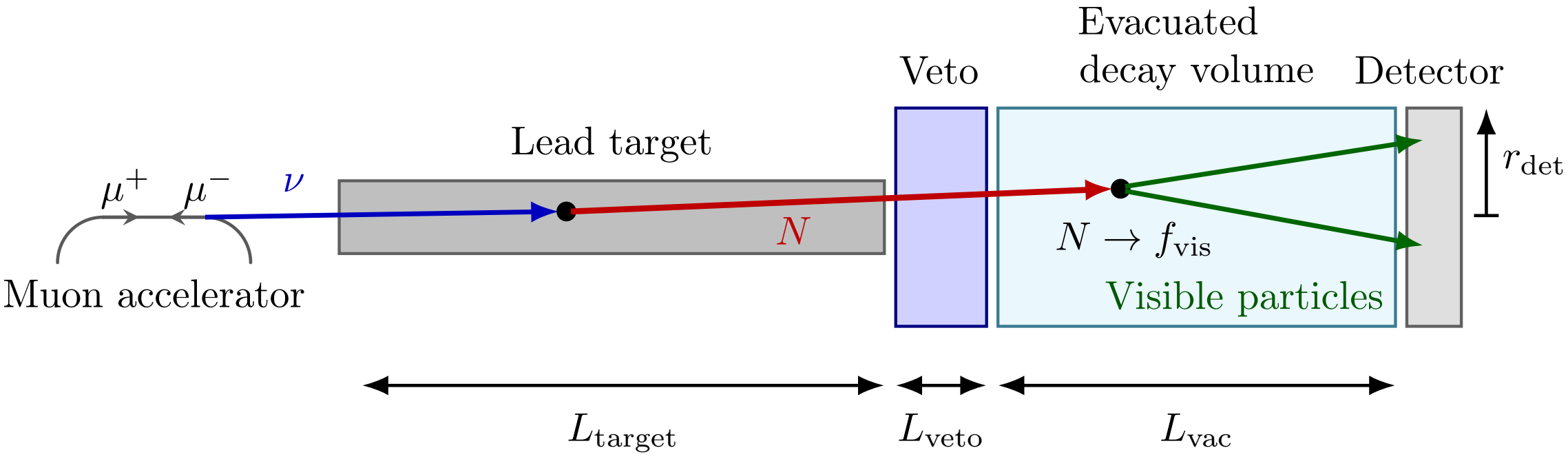
\begin{figure}[tbp]
\centering
\resizebox{0.9\linewidth}{!}{%
\begin{tikzpicture}[
    x=1cm,y=1cm,
    font=\small,
    >=Latex,
    nu/.style={-{Latex[length=2.5mm]},blue!75!black,line width=1.2pt},
    hnl/.style={-{Latex[length=2.5mm]},red!75!black,line width=1.5pt},
    daughter/.style={-{Latex[length=2.4mm]},green!40!black,line width=1.2pt},
    dim/.style={decorate,decoration={brace,mirror,amplitude=4pt},line width=0.55pt},
    markpt/.style={circle,fill=black,inner sep=1.75pt},
    lab/.style={font=\small,align=center}
]

% Lead target.
\path[fill=gray!50] (2.2,-0.32) rectangle (7.0,0.32);
\draw[gray!75!black,line width=0.75pt]
    (2.2,-0.32) rectangle (7.0,0.32);
%Veto system
\path[fill=blue!18] (7.1,-0.96) rectangle (7.9,0.96);
\draw[blue!50!black,line width=0.75pt]
    (7.1,-0.96) rectangle (7.9,0.96);

% Vacuum vessel.
\path[fill=cyan!7] (8.0,-0.96) rectangle (11.50,0.96);
\draw[cyan!50!black,line width=0.75pt]
    (8.0,-0.96) rectangle (11.50,0.96);
% Detector.
\path[fill=gray!25,draw=gray!75!black,line width=0.75pt]
    (11.60,-0.96) rectangle (12.08,0.96);
% Muon source.
% Muon source: upper part of the ring and its straight section.
\begin{scope}[ring/.style={thick,gray!70!black,line cap=round}]
  \coordinate (straightL) at (0.12,0.0);
  \coordinate (straightR) at (1.02,0.0);

  % The two bends join the straight with horizontal tangents.
  \draw[ring] (straightL) arc (90:180:0.40);
  \draw[ring] (straightL) -- (straightR);
  \draw[ring] (straightR) arc (90:0:0.40);

  % Counter-rotating beams entering the straight from opposite ends.
  \draw[ring,->,>=stealth] (straightL) -- (0.44,0.00);
  \draw[ring,->,>=stealth] (straightR) -- (0.70,0.00);
  \node[above=2pt,inner sep=0pt] at (0.32,0.00) {$\mu^+$};
  \node[above=2pt,inner sep=0pt] at (1.05,0.00) {$\mu^-$};

  \node[lab] at (0.57,-0.67) {Muon accelerator};
\end{scope}
% Neutrino, HNL, and visible daughters.
\draw[nu] (1.02,0.00) -- (4.14,0.05);
\node[blue!75!black] at (1.8,0.3) {$\nu$};
\node[markpt] at (4.20,0.05) {};
\draw[hnl] (4.24,0.05) -- (9.02,0.25);
\node[red!75!black,fill=gray!50,inner sep=1pt]
    at (6.2,-0.12) {$N$};
\node[markpt] at (9.08,0.25) {};
\draw[daughter] (9.12,0.27) -- (11.75,0.68);
\draw[daughter] (9.12,0.23) -- (11.75,-0.25);
% Physics labels.
\node[lab,anchor=south] at (4.60,0.35) {Lead target};
\node[lab,anchor=south] at (7.48,1.04)
    {Veto};
\node[lab,anchor=south] at (9.75,0.985)
    {\hspace{-5mm}Evacuated\\ decay volume};
\node[lab,fill=cyan!7,inner sep=1.4pt]
    at (9.20,-0.2) {$N\to f_\mathrm{ vis}$};
\node[lab,green!35!black] at (10.17,-0.72)
    {Visible particles};
\node[lab,anchor=south] at (11.8,1.04)
    {Detector};
% Material lengths.
\draw[<->, thick] (2.4,-1.48) -- (7.0,-1.48)
    node[midway,below=3pt]
    {$L_\mathrm{ target}$};
\draw[<->, thick] (7.1,-1.48) -- (7.9,-1.48)
    node[midway,below=3pt]
    {$L_\mathrm{ veto}$};
\draw[<->, thick] (8.0,-1.48) -- (11.50,-1.48)
    node[midway,below=3pt]
    {$L_\mathrm{ vac}$};
\draw[|->, thick] (12.3,0) -- (12.3,0.96)
    node[midway, right] {$r_\mathrm{ det}$};
\end{tikzpicture}%
}
\caption{Schematic illustration of the experimental setup. HNLs, $N$, are produced through neutrino upscattering in the lead target and subsequently decay in the evacuated decay volume. The visible decay products are detected at the end. If the veto system identifies incoming SM particles, this setup can measure neutrino scattering in the target.}
\label{fig:experimental_setup}
\end{figure}
%%%%%%%%%%%%%%%%%%%%%%%%%%%%%%%%%%%%%%%%%%%%%%%%%%%%%%%%

We consider a fixed-target setup aligned with the forward neutrino flux from muon decays in a straight section of a muon collider. The setup consists of a production target, a veto system, an evacuated decay volume, and a detector system for reconstructing the visible decay products as illustrated in Fig.~1. The upstream end of the target is located $100\, \mathrm{ m}$ downstream of the end of the straight section. 
As a benchmark, we consider a lead target with a density of $\rho_\mathrm{Pb}=11.35\, \mathrm{g\, cm^{-3}}$ and a longitudinal length of $L_\mathrm{ target}=200\, \mathrm{ m}$. We assume that the target radius is designed so that most of the collimated neutrino beam passes through it. A veto system with a length of $L_\mathrm{ veto}=5\, \mathrm{ m}$ and a cylindrical decay volume with the radius of $r_\mathrm{ det}=2\, \mathrm{ m}$ and  longitudinal length of $L_\mathrm{ vac}=100\, \mathrm{ m}$ are placed. 

The veto system may include a hadron absorber such as iron and a detector to identify incoming charged particles such as multiple scintillator layers as in the FASER experiment \cite{FASER:2023tle} (and an active muon shield if needed and possible). This setup can also measure neutrino scattering with final-state particles measured by the downstream detector (see Appendix~\ref{app:muon neutrino CC events} for details). TeV-scale muons produced in muon neutrino charged-current (CC) interactions have ranges of $\mathcal{O}(100)\, \mathrm{m}$ \cite{Groom:2001kq}. The choice of the long lead target with $L_\mathrm{target}=200\,\mathrm{m}$ is also motivated by enhancing the observable rate of these interactions.

Our $10\, \mathrm{TeV}$ MuC benchmark follows the tentative design in Refs.~\cite{Vanwelde:IMCC2026,Choi:2026yzw}.
The $\mu^+$ and $\mu^-$ beams circulate in opposite directions in a 10 km ring until they all decay. Each bunch contains $2\times10^{12}$ muons, and injection at 5 Hz over $10^7\, \mathrm{s}$ supplies $10^{20}$ muons per year per beam. The $360\, \mathrm{m}$ straight section around the interaction point accounts for 3.6\% of the decays and produces the forward neutrino beam. 

The angular divergence of the muon beam around the interaction point at $\pm~30\, \mathrm{ m}$ would be equal to $0.6\, \mathrm{ mrad}$ \cite{InternationalMuonCollider:2025sys} while the divergence outside this point would be $\lesssim 0.2\, \mathrm{ mrad}$ \cite{Choi:2026yzw}. The typical muon-decay angular scale is $1/\gamma\sim 0.02\, \mathrm{ mrad}$, assuming a $5\, \mathrm{ TeV}$ muon beam. Thus, the angular divergence of the forward neutrino flux is the same as that of the muon beam. 

We also consider a dedicated high-energy neutrino facility with a muon ring where a single straight section occupies up to $30\%$ of the circumference and $\mu^\pm$ circulate in opposite directions. Since muon collisions are not necessary in this facility, cooling requirements can be relaxed, reducing muon losses during beam preparation; motivated by the $8\%$ survival through the cooling in a preliminary collider design \cite{InternationalMuonCollider:2025sys}, we assume an increase of up to a factor of ten in the number of stored muons.
In total, this may enhance the number of muon decays in a straight section by nearly two orders of magnitude. 
Since no established design exists for such a facility, we treat the muon energy $E_\mu$ and the number of decays in a straight section per year per beam $N_\mu^\mathrm{dec}$ as free parameters, considering lower $E_\mu$ and up to 100 times higher $N_\mu^\mathrm{ dec}$, compared with the $10\, \mathrm{TeV}$ muon collider benchmark.

Neutrino upscattering through neutrino–HNL mixing produces HNLs that can traverse the target and decay visibly in the decay volume. Evacuation suppresses neutrino interactions that would produce charged leptons and hadronic showers. Appendix \ref{app:vacuum requirements} estimates the vacuum requirements. Additional background rejection could relax the requirements, allowing a residual-gas density comparable to that in NA62 \cite{NA62:2017rwk}.

The downstream detector measures the directions and momenta of visible decay products and identifies their particle species, enabling the reconstruction of a displaced vertex and, for fully reconstructed decay modes, the HNL invariant mass. The detailed implementation is left for future study.

We assume two detectors symmetrically placed at opposite ends of the straight section to maximize the observation of different flavor neutrinos and HNLs from the $\mu^\pm$ decays.

\section{Heavy neutral leptons and their signature}
\label{sec:HNL}

Heavy neutral leptons (HNLs) are gauge singlets and a minimal extension of the SM with HNLs is described by \cite{Minkowski:1977sc,Yanagida:1979as,Gell-Mann:1979vob,Gell-Mann:1979ijt,Mohapatra:1979ia,Schechter:1980gr}
\begin{align}
    \mathcal{L}\supset i\bar{N}\slashed{\partial}N
    -\left[\frac{1}{2}m_N\bar{N}^cN+y_{\alpha }\bar{L}_\alpha \tilde{H}N+\mathrm{h.c.}
    \right],
\end{align}
where $H$ and $L_\alpha$ ($\alpha = e, \mu, \tau$) are the SM Higgs doublet and the lepton doublets, respectively, and $\tilde{H}=i\sigma_2 H^*$. HNL mixing with neutrinos $U_{\alpha N}$ is determined by this Lagrangian after electroweak symmetry breaking.
In the following, we consider a Majorana HNL mixing with a single flavor of neutrinos.

HNLs can be produced via neutral-current (NC) scattering of neutrinos, $\nu + A \rightarrow N + X$, where $A$ denotes a target nucleus and $X$ denotes the hadronic final state. At the neutrino energies of interest, production is dominated by deep-inelastic scattering (DIS). The differential cross section can be expressed as
\begin{align}
    \frac{d\sigma_{\nu_\alpha A\to NX}}{dE_N d\Omega_N}
    = |U_{\alpha N}|^2
    \frac{d\widehat{\sigma}_{\nu_\alpha A\to NX}}{dE_N d\Omega_N},
\end{align}
where $E_N$ and $\Omega_N$ are the HNL energy and emission angle relative to the neutrino direction. $\widehat{\sigma}_{\nu\alpha A\to NX}$ denotes the DIS cross section \cite{Cooper-Sarkar:2011jtt} including the HNL mass \cite{Atkinson:2021rnp} with $|U_{\alpha N}|^2$ removed. In the limit $m_N\to 0$, this cross section approaches the SM NC neutrino scattering cross section. We calculate it using the NNPDF3.1 parton distribution functions at next-to-next-to-leading order (NNLO) with $\alpha_s(m_Z)=0.118$ \cite{NNPDF:2017mvq}, implemented through the LHAPDF6 library \cite{Buckley:2014ana}.

The produced HNL is typically emitted in a forward direction with the decay length of HNLs,
\begin{align}
    \lambda_N(E_N)=\frac{p_N}{m_N} \tau_N=\gamma_N\beta_N \tau_N,
    \qquad \tau_N=1/\Gamma_N,
    \label{eq:hnl_decay_length}
\end{align}
where $p_N=|\boldsymbol{p}_N|$ and $\Gamma_N\propto |U_{\alpha N}|^2$ is the total decay width.
Small mixing $U_{\alpha N}$ and large Lorentz boost allow HNLs to traverse the target and reach the decay volume, producing a displaced vertex with two or more visible particles. Due to $E_N\gg m_N$, these particles are collimated toward the downstream detector. The decay length is approximately $\lambda_N\simeq 3.7\, \mathrm{km}\,(p_N/1\,\mathrm{TeV})(10\, \mathrm{GeV}/m_N)^6(10^{-10}/|U_{\alpha N}|^2)$ for $\nu_e$-mixing and $\nu_\mu$-mixing.

For HNL masses in the $\mathrm{GeV}$ range, representative decay modes include CC processes such as $N\rightarrow \ell_\alpha^{-}\pi^{+}$, $N\rightarrow \ell_\alpha^- \ell_\beta^{+}\nu_\beta$, NC processes such as $N\rightarrow \nu_\alpha \pi^0$, $N\rightarrow \nu_\alpha \ell_\beta^+ \ell_\beta^-$, $N\rightarrow \nu_\alpha \nu_\beta\bar{\nu}_\beta$, and multihadron final states, as well as their charge conjugates \cite{Bondarenko:2018ptm}. For a Dirac HNL, the charge-conjugate channels are absent, and the total decay width $\Gamma_N$ is halved.
To estimate the signal, we approximate all decay kinematics by effective two-body decays into massless particles. We require both produced particles reach the detector. We approximate the branching ratio into visible final states with a reconstructed decay vertex as $B_{\mathrm{vis}}\equiv 1-\mathrm{Br}(N\rightarrow 3\nu,\nu\pi^0,\bar{\nu}\pi^0)$.
This simplified treatment neglects channel-dependent decay kinematics and provides an approximate estimate of the geometrical acceptance.

The expected number of signal events is 
\begin{align}
    N_\mathrm{signal} &
    =  \int^{x_\mathrm{target}} dx\, n_A  \int dE_\nu d\Omega_\nu \frac{dN_\nu}{dE_\nu d\Omega_\nu}
    \int dE_N d\Omega_N \frac{d\sigma_{\nu A\rightarrow N X}}{dE_Nd\Omega_N}\nonumber\\
    & \quad  \times \int_{\ell_\mathrm{in}}^{\ell_\mathrm{out}}\frac{d\ell}{\lambda_N}\,
    e^{-\ell/\lambda_N} B_{\mathrm{vis}}\,\epsilon_\mathrm{eff}(x,E_N,\Omega_N,\ell).
\end{align}
Here $dN_\nu/(dE_\nu d\Omega_\nu)$ is the neutrino spectrum from muon decays, $n_A$ is the target-nucleus number density, and $x$ is the HNL production position in a target ending at $x_\mathrm{target}$. Along the HNL trajectory, $\ell$, $\ell_{\rm in}$, and $\ell_{\rm out}$ are the distances from production to the decay point, fiducial entrance, and fiducial exit, respectively. The factor $\epsilon_{\rm eff}$ accounts for the geometrical acceptance of the target, decay volume, and detector.

We construct $dN_\nu/(dE_\nu d\Omega_\nu)$ from $dN_\nu/dE_\nu$ with a Gaussian muon-beam angular distribution, neglecting the intrinsic angular spread from muon decay. For the 10 TeV MuC benchmark, we assume $\sigma_\mu=0.2\, \mathrm{mrad}$ and neutrinos originate from the $360\, \mathrm{m}$ straight section \cite{Choi:2026yzw}. For high-energy neutrino factory benchmarks, we assume $\sigma_\mu=\mathrm{max} (0.2\, \mathrm{mrad},\, m_\mu/E_\mu)$.
The transverse spread of the neutrino beam and the length of the straight section have minor effects on results since the beam remains narrow compared with the decay volume and detector radii. For simplicity, we assume a $360\, \mathrm{m}$ straight section to evaluate the geometrical acceptance for all benchmarks. We have checked that, even for a $1000\, \mathrm{m}$ straight section, retaining the total number of muon decays in the straight section, the geometrical effect changes the sensitivity to $|U_{\alpha N}|^2$ by at most $5\, \%$.

\section{Background rejection strategy} 
\label{sec:BG}

HNL candidates are identified by visible displaced decays inside the decay volume. Background arises from SM particles produced by neutrino interactions. An upstream veto identifies charged particles produced by neutrino interactions with the target, while the hadron absorber in the veto system rejects almost all hadronic secondaries. Although neutrinos and neutral hadrons emerging from the end of the absorber can still enter the decay volume without a charged track, the low matter density strongly suppresses their interactions inside the vessel (see Appendix \ref{app:vacuum requirements} for the details). 

Unrelated charged tracks from different interactions in the same bunch passage through the straight section may also be reconstructed as a displaced vertex. Several charged particles, most of which are muons, can reach the decay volume per bunch passage in our setups (see Appendix \ref{app:muon neutrino CC events} for the details). Suppressing this combinatorial background requires reliable tagging of charged particles.

A remaining background is the decay of long-lived neutral hadrons, such as $K^0$, $\Lambda^0$, and $\Xi^0$. 
A useful discriminator is the visible invariant mass. For correctly identified particles originating from a single hadron decay, the true visible mass satisfies $M_\mathrm{ vis}\leq M_\mathrm{ hadron}$, even in the presence of missing neutrinos. For example,
$K_L\to\pi^\pm\ell^\mp\nu$ gives $m_{\pi\ell}^2=m_K^2-2m_KE_\nu^\ast$, where $E_\nu^\ast$ is the neutrino energy in the kaon rest frame. The masses of $K^0$, $\Lambda^0$, and $\Xi^0$ are 0.498, 1.116, and $1.314\,\mathrm{ GeV}$, respectively. A requirement such as $M_\mathrm{ vis}\gtrsim1.5\, \mathrm{ GeV}$ therefore excludes their correctly reconstructed decays at truth level. Its signal acceptance depends on the HNL mass and decay channel, in particular when neutrinos carry away part of the energy. 

The experimental usefulness of this separation depends on mass resolution and reconstruction tails. Magnetic spectrometers measure charged-particle momenta and directions, while calorimeters measure energies and impact positions of photons and neutral hadrons. MeV-scale invariant-mass resolutions have been achieved in selected kaon and hyperon decays at NA62, NA48, and E871 \cite{BNL:1998apv,NA48:1999dxg,NA48:2006jeq,NA62:2017rwk,NA62:2025yzs}, supporting mass reconstruction as a useful discriminator. These results do not, however, establish the background rejection at TeV-scale energies considered here, since these experiments measure particles with energies of $10$--$100\, \mathrm{ GeV}$.

To illustrate the relevant resolution scale for TeV-scale decay products, we extrapolate the NA62 charged-track momentum parameterization,
\begin{align}
    \sigma_p/p=\sqrt{(0.30\%)^2 + (0.005\%\cdot p/\mathrm{ GeV})^2},
\end{align}
and the track angular resolution, $60~\mu\mathrm{ rad}$ at $10\, \mathrm{ GeV}$ and $20~\mu\mathrm{ rad}$ at $50\, \mathrm{ GeV}$ \cite{NA62:2017rwk}. For a two-body decay, the variance for the invariant mass of the parent particle, $M$, is
\begin{align}
    \sigma_M^2\simeq \left(\frac{\partial M}{\partial p_1} \sigma_{p_1}\right)^2 +\left(\frac{\partial M}{\partial p_2} \sigma_{p_2}\right)^2 + \left(\frac{\partial M}{\partial \theta} \sigma_{\theta}\right)^2,
    \label{eq:Variance_Mass}
\end{align}
where $p_{1,2}$ are the momenta for the produced particles, $\theta$ is the opening angle for them, and we assume the three errors are independent. For $K_S\to \pi^+\pi^-$ with $p_{\pi^\pm}=1\, \mathrm{ TeV}$, assuming the angular resolution of $20~\mu\mathrm{ rad}$, Eq.~\eqref{eq:Variance_Mass} gives $\sigma_{M_{K}}\simeq 21\, \mathrm{ MeV}$. This illustrative resolution is well below the separation between the kaon mass and GeV-scale HNL mass.

Neutral final states require additional care. The NA62 photon-energy resolution is \cite{NA62:2017rwk} 
\begin{align}
    \sigma_E/E=\sqrt{\frac{(4.8\%)^2}{E/\mathrm{ GeV}}+\frac{(11\%)^2}{(E/\mathrm{ GeV})^2}+(0.9\%)^2},
\end{align}
and the NA48/2 position parameterization is $\sigma_x=\left[\left(4.2/\sqrt{E/\mathrm{ GeV}}\right)^2+0.6^2 \right]^{1/2}\, \mathrm{ mm}$ \cite{NA62:2014ybm}.
For $\pi^0\to\gamma\gamma$ with $E_\gamma=1\, \mathrm{ TeV}$ and $L=50\, \mathrm{ m}$, where $L$ is the distance between the decay point and the detector, error propagation gives $\sigma_{M_{\pi}}\lesssim 18\, \mathrm{ MeV}$, assuming the vertex reconstruction uncertainty $\sigma_L\lesssim1\, \mathrm{ m}$ and two separately reconstructed photon showers. The vertex must be constrained by accompanying charged tracks or dedicated directional measurements. Note that, for final states of neutral hadrons, the energy and position resolutions of NA62 are worse than those for photons \cite{NA62:2017rwk,aliberti_2019_6gy6z-70682}.

We should also note that when multiple neutral particles are emitted from a high-energy parent particle decay, calorimeters may not distinguish among these particles, since collimated particle showers may overlap. Treating an unresolved neutral cluster as a single massless particle provides an approximate mass estimator, whose uncertainty requires dedicated study. Hence, we neglect the channels of $N\to\nu\pi^0,\bar{\nu}\pi^0$ in our estimation.

Backgrounds can be further suppressed by exploiting the veto system together with kinematic, geometrical, and topological selections, such as energy and angle cuts and vertex cuts near the vessel walls and the narrow neutrino beam.
For reconstructed HNL decays, requiring the reconstructed momentum to point back to the target may further suppress backgrounds. See also Ref.~\cite{SHiP:2015vad} for HNL background rejection strategies at SHiP, noting the different HNL mass range and experimental configuration.

In the following, we assume negligible backgrounds and $100\, \%$ signal reconstruction and selection efficiency in our setup. A quantitative assessment of the surviving backgrounds and signal efficiency for a specific detector design requires dedicated simulations, which is left for future work.

\section{Results}
\label{sec:results}

\begin{figure*}[t!]
\vskip-6pt
    \centering
    \includegraphics[width=0.50\columnwidth,trim=0mm 3mm 3mm 0mm,
        clip]{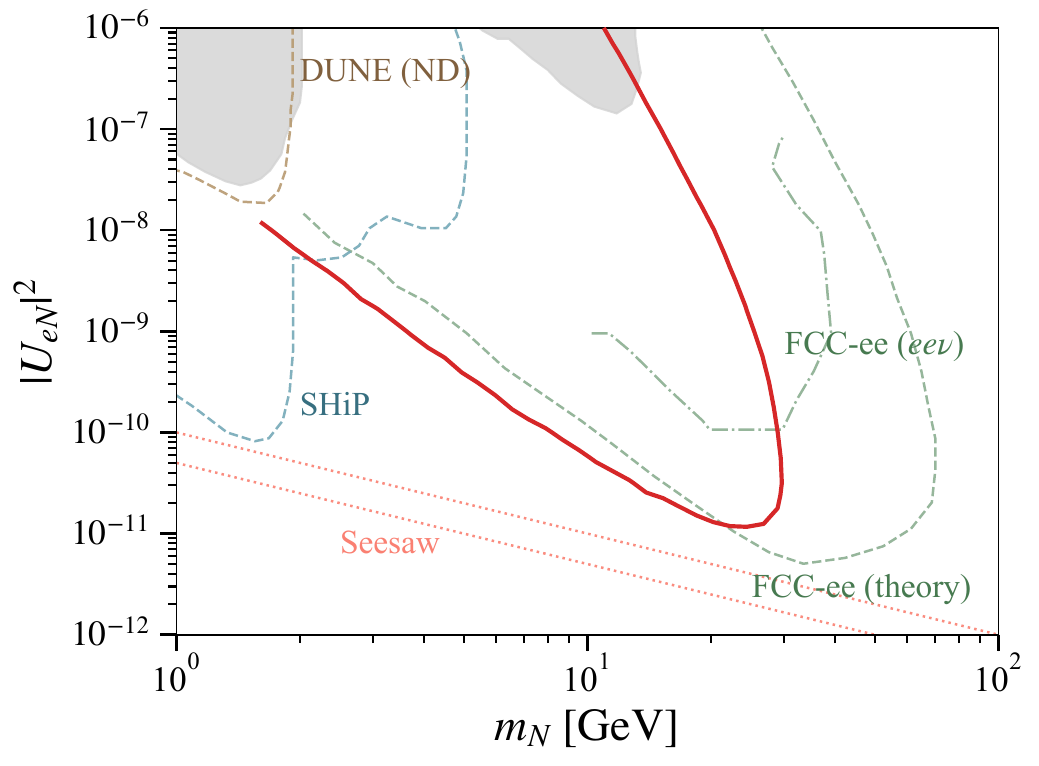}%
    \hfill
    \includegraphics[width=0.50\columnwidth,trim=0mm 3mm 3mm 0mm,
        clip]{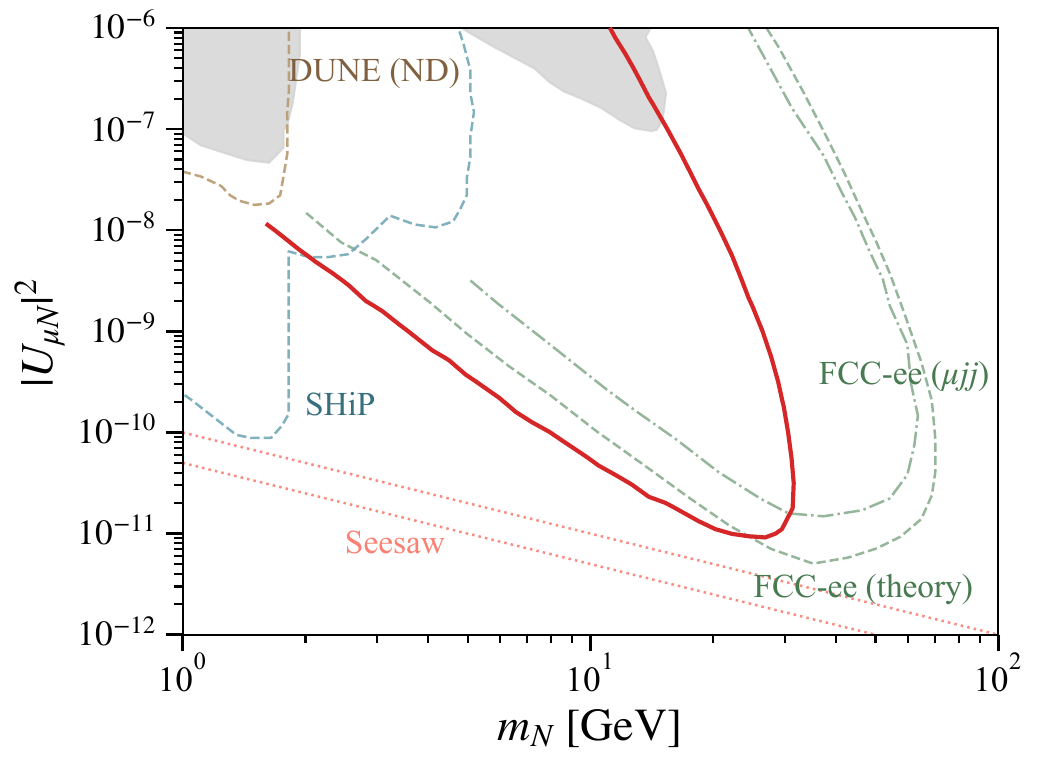}
    \vskip-3pt
    \caption{Contours of three events (solid lines) for HNLs mixing with electron neutrinos (left) and muon neutrinos (right) for the benchmark fixed-target experiment with a 10 TeV muon collider (see text for details), assuming ten years of data taking with two symmetrically placed detectors and negligible background. The seesaw lines correspond to the naive seesaw relation, $|U_{\alpha N}|^2=m_\nu/m_N$ with $m_\nu=0.05$ and $0.1\, \mathrm{ eV}$.
    }
    \label{fig:sensitivity_MuC}
\end{figure*}

Fig.~\ref{fig:sensitivity_MuC} shows the projected sensitivity (the 3-event contour reach) of the fixed-target experiment for the neutrino beam from the 10 TeV MuC.
The gray shaded regions are the existing constraints \cite{Fernandez-Martinez:2023phj} from collider and beam-dump experiments. Complementary constraints arise from meson decay, electroweak precision measurements, neutrinoless double-beta decay, and neutrino long-baseline experiments as well as BBN+CMB \cite{Boyarsky:2020dzc,Akita:2026gee} and supernova observations \cite{Carenza:2023old}. We also plot the projected reach from other future experiments including FCC-ee (dashed: three events with visible HNL decays inside the detector; dot-dashed: projected 95\% CL sensitivity to $ee\nu$ and $\mu jj'$ searches in the left and right panels, respectively) \cite{Drewes:2022rsk,Bellagamba:2025xpd,deBlas:2025gyz}, SHiP \cite{SHiP:2018xqw,Ovchynnikov:2023cry,Albanese:2878604}, and the DUNE near detector \cite{Berryman:2019dme,Ballett:2019bgd,Coloma:2020lgy,Breitbach:2021gvv}. 

The proposed setup could probe mixing well below existing laboratory bounds, reaching $|U_{\alpha N}|^2\sim 10^{-8}$--$10^{-11}$ around $m_N=2$--$20\, \mathrm{ GeV}$. It provides access to higher HNL masses beyond the meson-decay production range in SHiP and the DUNE near detector. In addition, the projected reach could probe smaller mixing strengths than even the most ideal FCC-ee projection in the range of $m_N=2$--$20\, \mathrm{ GeV}$. 

\begin{figure*}[t!]
\vskip-6pt
    \centering
    \includegraphics[width=0.333\textwidth,
        trim=0mm 3mm 3mm 0mm,
        clip]{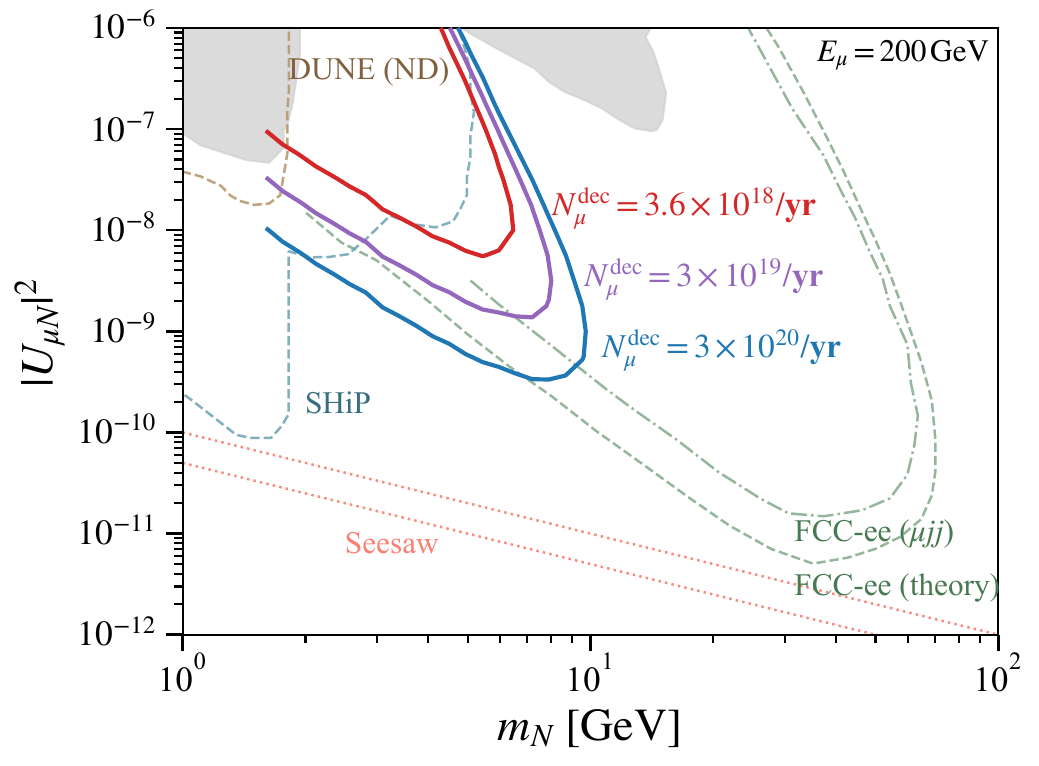}%
        \hfill
    \includegraphics[width=0.333\textwidth,
        trim=0mm 3mm 3mm 0mm,
        clip]{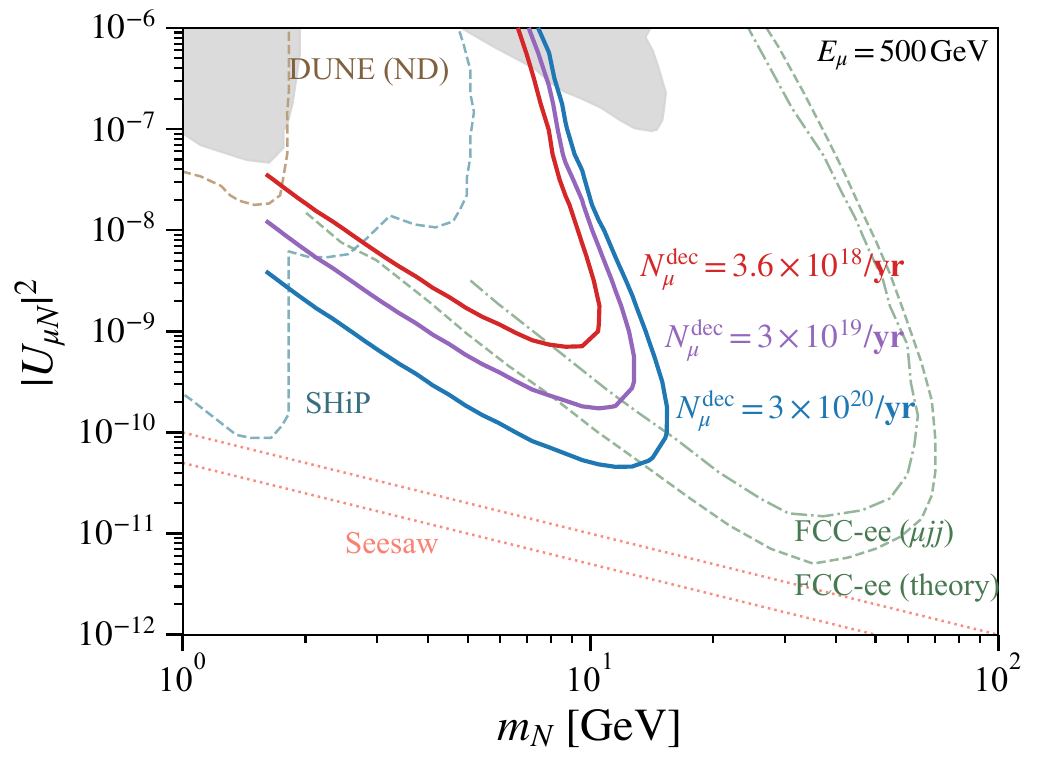}%
        \hfill
    \includegraphics[width=0.333\textwidth,
        trim=0mm 3mm 3mm 0mm,
        clip]{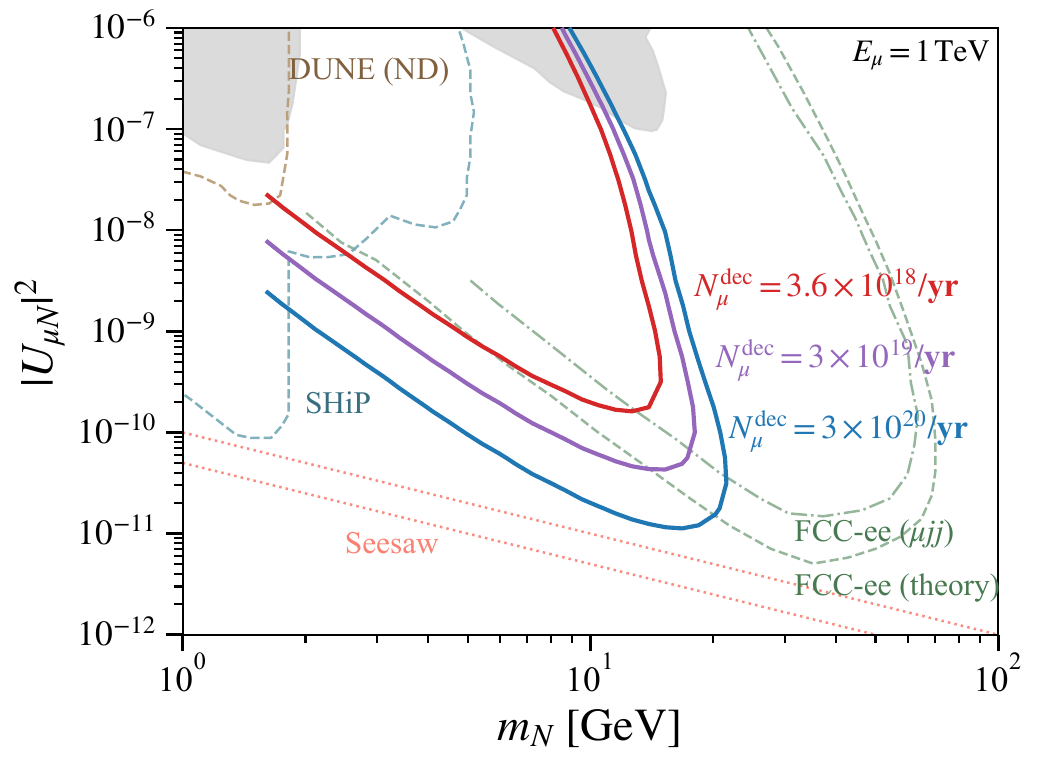}
    \vskip-3pt
    \caption{Contours of three events (solid lines) for HNLs mixing with $\nu_\mu$  at a dedicated high-energy neutrino factory with $N_\mu^\mathrm{ dec}=3.6\times 10^{18}/\mathrm{yr},~3\times 10^{19}/\mathrm{yr},~3\times 10^{20}/\mathrm{yr}$ of decays at a straight section in a muon ring per year per beam and $E_\mu=200\, \mathrm{ GeV}$ (left),  $E_\mu=500\, \mathrm{ GeV}$ (middle), $E_\mu=1\, \mathrm{ TeV}$ (right). We assume ten years of data taking with two symmetrically placed detectors and negligible background. $N_\mu^\mathrm{ dec}=3.6\times 10^{18}/\mathrm{yr}$ corresponds to the number of the 10 TeV MuC benchmark.}
    \label{fig:sensitivity_MuC_others}
\end{figure*}

Fig.~\ref{fig:sensitivity_MuC_others} shows the projected sensitivities of a dedicated high-energy neutrino facility from $E_\mu=200~\mathrm{GeV}$ to $1~\mathrm{TeV}$, with different numbers of muon decays in the straight section. Some configurations probe parameter regions complementary to those accessible to other proposed experiments. They could access lower mixing beyond the 10 TeV muon collider benchmark sensitivity for $m_N\lesssim20\, \mathrm{ GeV}$ in Fig.~\ref{fig:sensitivity_MuC}, highlighting the potential of lower-energy, high-intensity muon facilities.

The upper bound of the projected sensitivity at large mixing occurs when HNLs decay too early to reach the decay volume. If the veto length $L_\mathrm{ veto}$ is longer, the sensitivity at large mixing degrades.
At small mixing, most HNLs escape the decay volume before decaying, and the number of signal events scales as $N_\mathrm{signal}\propto|U_{\alpha N}|^2/\lambda_N\propto |U_{\alpha N}|^4$. For GeV-scale HNLs, the decay length scales as $\lambda_N\propto E_N/(|U_{\alpha N}|^2 m_N^6)$, implying that the sensitivity at larger mass 
extends to smaller mixing. For a Dirac HNL, the decay length doubles, and the lower bound shifts upward by a factor of approximately $\sqrt{2}$. 

HNLs from neutrino scattering have a larger angular spread than the neutrino beam, and not all of them enter the decay volume. Consequently, increasing the width of the decay volume and detector leads to an increase in the signal.  Lengthening the collider straight section, target, or decay volume also increases the yield.
Increasing the initial energy of the muons enhances the production cross section for HNLs, but also increases their decay length; these two effects nearly cancel in the small-mixing regime. Nevertheless, the narrower angular distribution of higher-energy HNLs can increase the yield.

%%%%
\section{Conclusion}
\label{sec:conclusion}

Future muon accelerators developed for a high-energy muon collider would provide intense, collimated high-energy neutrino beams for studies of neutrino physics. We have investigated a fixed-target experiment to search for GeV-scale HNLs, motivated by neutrino masses and the baryon asymmetry of the Universe. HNLs produced by neutrino upscattering in lead can decay in the evacuated decay volume downstream of the target. HNL production through neutrino scattering provides access to masses beyond the meson-decay production range of conventional beam-dump searches, while the high beam energy and intensity could yield the estimated sensitivities complementary to and beyond the projected FCC-ee reach. The sensitivities are also complementary to searches in $\mu^+\mu^-$ collisions for HNLs with larger masses and mixing \cite{Li:2023tbx,Mekala:2023diu,Kwok:2023dck,Cao:2024rzb,Kitano:2025xaj}.

A central challenge is the rejection of backgrounds induced by the intense neutrino beam. An evacuated decay volume such as that used in NA62 suppresses SM particle interactions within the signal region, while an upstream veto and displaced-vertex reconstruction can reject incoming charged particles. Decays of long-lived neutral hadrons require additional discrimination, for which the reconstructed visible invariant mass offers a promising handle. Our sensitivity estimates assume negligible surviving backgrounds and unit signal reconstruction and selection efficiency. Establishing a realistic sensitivity requires a dedicated simulation. 

The proposed experiment could also offer opportunities for a broader neutrino physics program. Neutrino scattering in the target may extend to studies of nucleon structure and quark mixing \cite{Bigi:2001xb,Mangano:2001mj,Marzocca:2025inb}, electroweak measurements through neutrino–electron scattering \cite{deGouvea:2025zfq}, non-standard neutrino interactions \cite{Kling:2025zsb,Liu:2024ywd}, and neutrino-portal dark matter \cite{Adhikary:2024tvl}. A high-energy neutrino factory may also give opportunities to investigate the physics of the tau neutrino--the least understood of the three neutrino flavors \cite{Dutta:1999jg}.

A future muon accelerator in the high-energy muon collider project and a corresponding forward neutrino detector could greatly advance our understanding of neutrino physics in the Standard Model and beyond. 

\section*{Acknowledgments}
\noindent
We thank Koichi Hamaguchi and Maksym Ovchynnikov for carefully reading the manuscript and valuable comments, in particular Hamaguchi’s suggestions and Ovchynnikov’s comments on the SHiP experiment.
We thank Kento Asai and Yasuyuki Okumura for useful discussions.
This work was supported by JSPS KAKENHI Grant Numbers 24KJ0060 (KA) and 25KJ0779 (TY).

The authors used ChatGPT (GPT-6 Sol and GPT-6 Astra) to assist in checking derivations, identifying possible inconsistencies, and improving the presentation of the manuscript. All AI-assisted outputs were independently checked by the authors, who take full responsibility for the content.

%%%%%%%%%%%%%%%%%%%%%%%%%%%
\appendix

\section{Comparisons with earlier studies}
\label{app:comparison}

HNL production through neutrino upscattering with natural rock has been explored for forward neutrino detectors at the LHC \cite{Kamp:2025phs} and at a 10 TeV muon collider \cite{Choi:2026yzw}. Ref. \cite{Kamp:2025phs} searches for muons from HNL decays in upstream rock, while Ref. \cite{Choi:2026yzw} considers HNL production in both rock and detector material. Building on these studies, we investigate a dedicated configuration that spatially separates a dense production target from an evacuated decay volume. This separation retains a substantial target column density for HNL production while suppressing neutrino and neutral hadron interactions in the decay region independently of the production rate. Our focus is therefore on a configuration designed to address a central background challenge of neutrino-induced HNL searches. We quantify the residual-gas requirements in Appendix \ref{app:vacuum requirements} and discuss rejection of SM particles emerging from the target in Section \ref{sec:BG} and Appendix \ref{app:muon neutrino CC events}. The projected reach remains conditional on the achievable background rejection and signal efficiency.

We further extend the study beyond muon collider facilities to dedicated high-energy neutrino factories with longer straight sections and relaxed muon cooling requirements. In the long-lived regime, the reduced production cross section at lower beam energies can be largely compensated by an increased decay probability, making useful muon intensity and geometrical acceptance central to the reach. This motivates lower-energy, higher-intensity configurations as a complementary route to small HNL mixing, subject to accelerator and detector feasibility studies.

\section{Muon neutrino CC events and their time distribution}
\label{app:muon neutrino CC events}

\begin{figure*}[t!]
\vskip-6pt
    \centering
    \includegraphics[width=0.5\columnwidth,trim=0mm 3mm 2mm 0mm,
        clip]{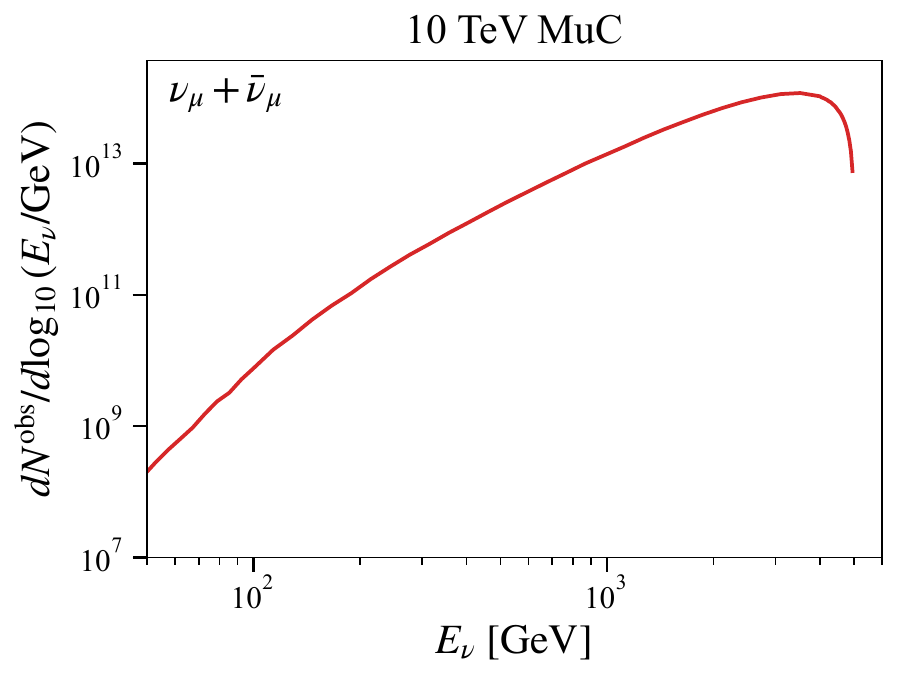}%
    \hfill
    \includegraphics[width=0.5\columnwidth,trim=0mm 3mm 2mm 0mm,
        clip]{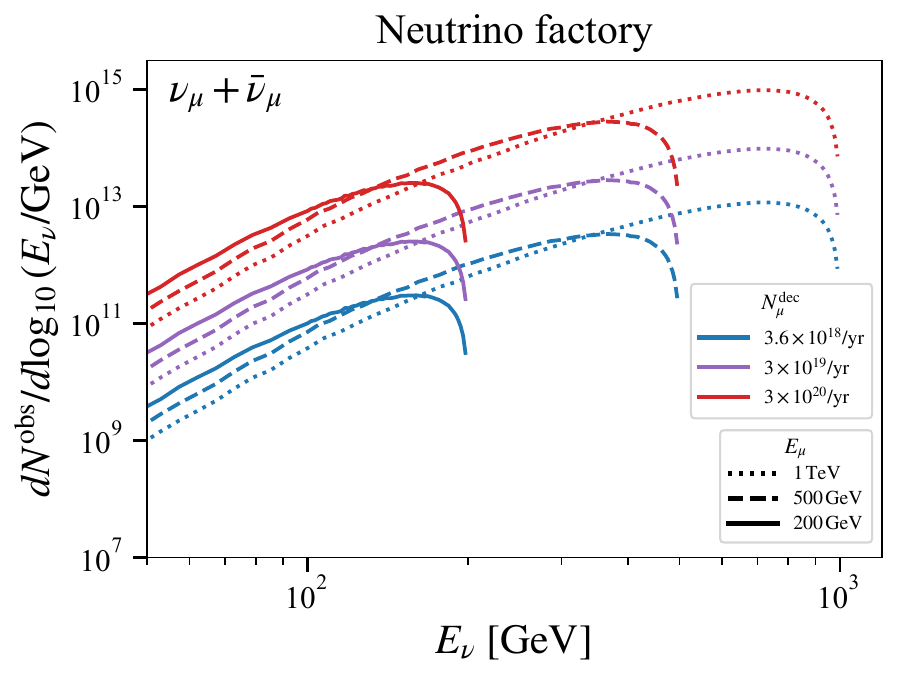}
    \vskip-3pt
    \caption{The energy spectra of observable muon neutrino and muon antineutrino CC interactions produced in the benchmark fixed-target experiment with a 10 TeV muon collider (left) and a dedicated high-energy neutrino factory (right) (see text for details). We assume ten years of data taking with two symmetrically placed detectors. $N_\mu^\mathrm{ dec}=3.6\times 10^{18}/\mathrm{yr}$ corresponds to the number of the 10 TeV MuC benchmark.}
    \label{fig:Nu_spectrum}
\end{figure*}

The proposed setup can observe neutrino interactions in the target if the veto system tags incoming SM particles. These interactions provide opportunities for neutrino physics measurements, but also induce backgrounds to searches for new physics. Muons produced in muon neutrino CC interactions dominate the detectable events emerging from the target owing to their penetrating nature. We estimate the detectable muon neutrino flux and discuss its time distribution, which follows the bunch structure of the circulating muon beam, as input for future detailed background studies.

TeV-scale muons have ranges of $\mathcal{O}(100)\, \mathrm{m}$ in lead \cite{Groom:2001kq}. For the lead target with the longitudinal length of $L_\mathrm{target}=200\, \mathrm{m}$ in our setup, some muons lose sufficient energy in the target to stop before reaching the veto system and the detector. The fraction reaching both systems depends on the muon energy and production point, as well as the target geometry and detector acceptance. For concreteness, we assume the radius of the lead target with $\rho_\mathrm{Pb}=11.35\, \mathrm{g\, cm^{-3}}$ is $r_\mathrm{Pb}=40\, \mathrm{cm}$, and air with $\rho_\mathrm{air}=1.225\times 10^{-3}\, \mathrm{g\, cm^{-3}}$ exists outside the target in a tunnel. 

Fig.~\ref{fig:Nu_spectrum} shows the energy spectra of muon neutrino and antineutrino CC interactions in the lead target with produced muons reaching both a veto system and a detector in the 10 TeV MuC benchmark and high-energy neutrino factory benchmarks. At lower neutrino energies, the produced muons typically have lower energy and shorter ranges in lead so that a smaller fraction emerge from the target and reach both the veto system and the downstream detector. In our setups, a substantially larger number of $\nu_\mu$ and $\bar{\nu}_\mu$ CC interactions can be observed than in the setups in the previous studies \cite{InternationalMuonCollider:2025sys,Choi:2026yzw,Burk:2026fox}.

Next, we discuss the time distribution of the muon tracks from the $\nu_\mu$ and $\bar{\nu}_\mu$ CC events. A muon bunch takes $33\,\mu\mathrm{s}\, (C/10\, \mathrm{km})$ to complete one turn around a muon ring with a circumference of $C$. If $n_\mathrm{bunch}$ bunches for each $\mu^\pm$ beam circulate simultaneously at equal intervals within the ring, the time between successive bunch passages through the straight section is $33\,\mu\mathrm{s}\, (C/10\, \mathrm{km})(1/n_\mathrm{bunch})$. Thus, given detector dead times of $\mathcal{O}(100)\, \mathrm{ns}$, each bunch passage is typically independent.

We estimate the number of muon tracks reaching both the veto system and the detector in a single bunch passage, which may accompany an HNL decay. After a bunch is injected, as the bunch circulates, the muons within the bunch decay. First, we estimate the peak mean number of $\mu^\pm$ tracks per bunch passage, denoted by $\lambda_\pm^0$. This peak occurs on the first passage after injection, when the stored muon population is largest.
For the $10\, \mathrm{TeV}$ MuC benchmark, the peak mean number of $\mu^-\, (\mu^+)$ tracks is $\lambda_-^0=17.7$ and $\lambda_+^0=13.3$.

We also estimate the mean number of unrelated CC muon tracks accompanying an observed HNL decay in the same bunch passage. At time $t$ after injection, the mean track number per passage is $\lambda_\pm(t)=\lambda_{\pm}^0e^{-t/\tau_{\rm lab}}$, where $\lambda_{\pm}^0$ is the peak mean number for $\mu^\pm$ tracks and $\tau_{\rm lab}=\gamma_\mu\tau_\mu$ is the laboratory-frame muon lifetime with the muon rest-frame lifetime $\tau_\mu$ and $\gamma_\mu=E_\mu/m_\mu$. The expected HNL signal yield per passage follows the same exponential dependence, since both yields are proportional to the surviving bunch population. Weighting the track number by the
expected HNL signal yield over a store of duration $T$, we obtain
\begin{align}
\langle \lambda_{\mu^\pm}\rangle_{\rm HNL}
&\simeq \frac{\int_0^T dt\, e^{-t/\tau_{\rm lab}}\,\lambda_\pm(t)}{\int_0^T dt\, e^{-t/\tau_{\rm lab}}}= \frac{\lambda_{\pm}^0}{2}\left(1+e^{-T/\tau_{\rm lab}}\right).
\end{align}
If muons circulate in the ring until they all decay, $\langle \lambda_{\mu^\pm}\rangle_{\rm HNL}\simeq\lambda_\pm^0/2$ as $T\to \infty$. For the 10 TeV MuC benchmark, in the complete-decay limit, an observed HNL decay is accompanied on average by 8.9 unrelated $\mu^-$ tracks in the $\nu_\mu$ beam or 6.7 unrelated $\mu^+$ tracks in the $\bar\nu_\mu$ beam.

For high-energy neutrino factory benchmarks, the peak mean number of muon tracks per bunch passage depends on the ring geometry and bunch structure, both of which remain unspecified.
For an illustrative reference, we consider a $10\, \mathrm{km}$ ring with a $360\, \mathrm{m}$ straight section, a $25\, \mathrm{Hz}$ fill repetition rate, ten bunches per beam per fill, $n_\mathrm{bunch}=10$, at equal intervals in a ring. The initial number of muons in a bunch is, assuming $10^7\, \mathrm{s}$ of operation per year and that essentially all stored muons decay in the ring,
\begin{align}
n_\mu^\mathrm{bunch,0}=3.3\times10^{12}\, \left(\frac{N_\mu^\mathrm{dec}}{3\times10^{20}/\mathrm{yr}}\right)\left(\frac{25\, \mathrm{Hz}}{f}\right)\left(\frac{10}{n_\mathrm{bunch}}\right)\left(\frac{360\, \mathrm{m}}{L_\mathrm{straight}}\right)\left(\frac{C}{10\, \mathrm{km}}\right),
\label{nmu0_bunch}
\end{align}
with a fixed number of muon decays $N_\mu^\mathrm{dec}$ in the straight section per year per beam.
On the first passage after injection, the expected number of muon decays in the straight section is $n_\mu^{\rm decay,0}\simeq n_\mu^{\rm bunch,0}L_{\rm straight}/(\gamma_\mu c\tau_\mu)$. Using Eq.~\eqref{nmu0_bunch}, we obtain
\begin{align}
    n_\mu^{\mathrm{decay, 0}}=1.9\times10^8\, \left(\frac{N_\mu^\mathrm{dec}}{3\times10^{20}/\mathrm{yr}}\right)\left(\frac{25\, \mathrm{Hz}}{f}\right)\left(\frac{10}{n_\mathrm{bunch}}\right)\left(\frac{C}{10\, \mathrm{km}}\right)\left(\frac{1\, \mathrm{TeV}}{E_\mu}\right).
    \label{nmu0_decay}
\end{align}
In reality, a high-energy factory may have a longer straight section. However, the expected number of decays on the first passage is approximately independent of $L_{\rm straight}$ as in Eq.~\eqref{nmu0_decay}. At fixed $N_\mu^{\rm dec}$, ring circumference, beam energy, and fill repetition rate, a longer straight section increases the decay probability per passage in proportion to its length and reduces the required bunch population by the same factor. However, a longer straight section broadens the neutrino beam at the target, and then a larger target radius may be needed to intercept the same fraction of the flux. This geometrical effect primarily affects only the radius of the lead target because the neutrino beam remains narrow compared to the size of the veto system and the detector.

Our numerical simulations for high-energy neutrino factory benchmarks find that the peak mean numbers of $\mu^-\, (\mu^+)$ tracks reaching both the veto system and the detector in the first bunch passage are $11.6\, (9.9)\, \left(n_\mu^\mathrm{bunch,0}/(3.3\times 10^{12})\right)$ for $E_\mu=1\, \mathrm{TeV}$, $5.9\, (5.1)\, \left(n_\mu^\mathrm{bunch,0}/(3.3\times 10^{12})\right)$ for $E_\mu=500\, \mathrm{GeV}$, and $1.0\, (0.90)\, \left(n_\mu^\mathrm{bunch,0}/(3.3\times 10^{12})\right)$ for $E_\mu=200\, \mathrm{GeV}$.
As discussed in the previous paragraphs, the mean number of unrelated CC muon tracks accompanying an observed HNL decay in the same bunch passage is $\langle \lambda_{\mu^\pm}\rangle_{\rm HNL}\simeq \lambda_\pm^0/2$.

HNL decays would therefore be accompanied by several $\mu^-$ and $\mu^+$ tracks produced by $\nu_\mu$ and $\bar{\nu}_\mu$ CC interactions. The $\nu_\mu$ and $\bar{\nu}_\mu$ CC interactions are separately observed in the opposite-side detectors. The spatial information of these tracks must be precisely tagged by a veto system and a detector, and distinguished from HNL decay products using vertex reconstruction. In addition, while most of the muon tracks produced by standard neutrino interactions may point back to the target, the muon tracks from HNL decays do not necessarily do so. This difference may allow for further background suppression. An active muon shield, if installed, could further reduce the number of muon tracks.

\section{Vacuum requirements for the decay volume}
\label{app:vacuum requirements}

Neutrino and neutral hadron interactions with residual gas inside the vacuum vessel constitute a potential background to the proposed search. We estimate the required vacuum level by conservatively demanding at most one such interaction over data-taking time before event selection. This requirement could be relaxed if vertex cuts near the narrow neutrino beam are applied for background from neutrino interactions and if charged particles accompanying neutral hadrons at the production point are identified for background from neutral hadron interactions. Other kinematic, geometrical, and topological selections may also be useful for this relaxation. 

The number of neutrino interactions with residual gas is estimated as
\begin{align}
    N^\mathrm{int}_\nu\simeq \epsilon N_\nu T N_A \rho_\mathrm{vac} \ell_\mathrm{ vac}\sum\sigma_\nu ,
\end{align}
where $\epsilon\leq 1$ is the selection efficiency and $N_\nu\simeq N_\mu^\mathrm{dec}$ is the number of neutrinos per species and per year from muon decays in the straight section, reaching the evacuated decay volume. $T$ is the data-taking time, $N_A$ is the Avogadro constant, $\rho_\mathrm{vac}$ is the mass density in the decay volume, and $\ell_\mathrm{vac}$ is the length of the decay volume. The summation is taken over observed neutrinos, antineutrinos, and flavors. $\sigma_\nu$ is the total scattering cross section of neutrinos \cite{Cooper-Sarkar:2011jtt},
\begin{align}
    \sigma_\nu\simeq 8\times10^{-36}\, \mathrm{cm}^2\, \left(\frac{E_\nu}{1\, \mathrm{TeV}}\right),\ \ \ \ \sigma_{\bar{\nu}}\simeq 5\times10^{-36}\, \mathrm{cm}^2\, \left(\frac{E_\nu}{1\, \mathrm{TeV}}\right).
\end{align}
For our $10\, \mathrm{TeV}$ MuC benchmark, $N^\mathrm{int}_\nu$ is 
\begin{align}
    N^\mathrm{int}_\nu\simeq 1.7\times10^{13}\, \epsilon\left(\frac{N_\nu}{3.6\times 10^{18}/\mathrm{yr}}\right)\left(\frac{T}{10\, \mathrm{yr}}\right)\left(\frac{\rho_{\rm vac}}{1\, \mathrm{g/cm^3}}\right)\left(\frac{\ell_\mathrm{vac}}{100\, \mathrm{m}}\right)\left(\frac{E_\nu}{3\, \mathrm{TeV}}\right),
\end{align}
where we have taken the average neutrino energy of $3\,\mathrm{TeV}$ in a $10\, \mathrm{TeV}$ MuC \cite{InternationalMuonCollider:2025sys}. The requirement of the vacuum level for $N^\mathrm{int}_\nu<1$ corresponds to
\begin{align}
    \rho_\mathrm{vac}\simeq 6\times10^{-14}\, \mathrm{g/cm^3}\, \frac{1}{\epsilon}\left(\frac{3.6\times 10^{18}/\mathrm{yr}}{N_\nu}\right)\left(\frac{10\, \mathrm{yr}}{T}\right)\left(\frac{100\, \mathrm{m}}{\ell_\mathrm{vac}}\right)\left(\frac{3\, \mathrm{TeV}}{E_\nu}\right)\left(\frac{N^\mathrm{int}_\nu}{1}\right).
\end{align}
This corresponds to the pressure $P\simeq 5\times10^{-8}\, \mathrm{mbar}$ for $\epsilon=1$, assuming the residual gas is air at $T=273\, \mathrm{K}$.

Next, we evaluate the number of neutral hadron interactions with residual gas inside the vacuum vessel. Almost all of the produced neutral hadrons are captured by the hadron absorber in the veto system but neutral hadrons produced at the end of the absorber reach the vacuum vessel and strongly interact with residual gas. The number of neutral hadron interactions with residual gas is estimated as
\begin{align}
    N^\mathrm{int}_h\simeq \epsilon' N_\nu T Y_h^\mathrm{out} \frac{\rho_\mathrm{vac} \ell_\mathrm{vac}}{\Lambda_{h, \mathrm{gas}}},
\end{align}
where $\epsilon'$ is the selection efficiency,  $\Lambda_{h,\mathrm{gas}}=90.1\, \mathrm{g\, cm^{-2}}$ is the nuclear interaction length in the standard air \cite{ParticleDataGroup:2026mpi}, which is approximately independent of the energy of interest. $Y_h^\mathrm{out}$ is the mean yield of neutral hadrons entering the decay volume, assuming that the hadron absorber is made of iron,
\begin{align}
    Y_h^\mathrm{out}\simeq  N_A\Lambda_{h,\mathrm{Fe}}\sum y_h\sigma_\nu^\mathrm{NC},
\end{align}
with the nuclear interaction length in iron $\Lambda_{h,\mathrm{Fe}}=132.1\, \mathrm{g\, cm^{-2}}$ \cite{ParticleDataGroup:2026mpi} and the average number of neutral hadrons produced in a neutrino scattering $y_h$. Here we assume that neutral hadron production from the neutrino CC interaction at the end of the iron absorber is rejected by observing charged particles in a veto system. The NC cross sections for both neutrinos and antineutrinos are $\sigma_{\nu}^\mathrm{NC}\simeq 0.25 \sigma_{\nu}$ \cite{Cooper-Sarkar:2011jtt}. For our $10\, \mathrm{TeV}$ MuC benchmark, $N^\mathrm{int}_h$ is
\begin{align}
    N^\mathrm{int}_h \simeq 6.2\times 10^{12}\, \epsilon' y_h \left(\frac{N_\nu}{3.6\times 10^{18}/\mathrm{yr}}\right)\left(\frac{T}{10\, \mathrm{yr}}\right)\left(\frac{\rho_{\rm vac}}{1\, \mathrm{g/cm^3}}\right)\left(\frac{\ell_\mathrm{vac}}{100\, \mathrm{m}}\right)\left(\frac{E_\nu}{3\, \mathrm{TeV}}\right).
\end{align}
The requirement of the vacuum level for $N^\mathrm{int}_h<1$ corresponds to
\begin{align}
    \rho_\mathrm{vac}\simeq 1.6\times10^{-13}\, \mathrm{g/cm^3}\, \frac{1}{\epsilon' y_h}\left(\frac{3.6\times 10^{18}/\mathrm{yr}}{N_\nu}\right)\left(\frac{10\, \mathrm{yr}}{T}\right)\left(\frac{100\, \mathrm{m}}{\ell_\mathrm{vac}}\right)\left(\frac{3\, \mathrm{TeV}}{E_\nu}\right)\left(\frac{N^\mathrm{int}_h}{1}\right).
\end{align}
The required density for $N^\mathrm{int}_h<1$ with $\epsilon'=y_h=1$ is three times larger than that for $N^\mathrm{int}_\nu<1$ with $\epsilon=1$. This corresponds to the pressure $P\simeq 10^{-7}\, \mathrm{mbar}$ assuming the residual gas is air at $T=273\, \mathrm{K}$.

 The required pressure with $\epsilon=\epsilon'=y_h=1$ is $\mathcal{O}(10)$ times lower than that in the NA62 experiment ($10^{-6}\, \mathrm{mbar}$) \cite{NA62:2017rwk} but higher than those achieved in the KATRIN experiment ($10^{-11}\, \mathrm{mbar}$) \cite{KATRIN:2016xaz} and the LIGO experiment ($10^{-8}\, \mathrm{mbar}$) \cite{aLIGO:2020wna}.  

For our dedicated high-energy neutrino factory benchmarks, neutrino energy $E_\nu$ is smaller while the number of neutrinos $N_\nu$ is larger than the $10\, \mathrm{TeV}$ MuC benchmark. The required density inside the vacuum vessel scales as $(E_\nu N_\nu)^{-1}\simeq (E_\mu N_\mu^\mathrm{dec})^{-1}$. For example, for the benchmark with $E_\mu=1\,\mathrm{TeV}$ and $N_\mu^\mathrm{dec}=3\times 10^{20}/\mathrm{yr}$, a residual gas density that is about 20 times lower is required. For the benchmark with $E_\mu=500\, \mathrm{GeV}$ and $N_\mu^\mathrm{dec}=3\times 10^{19}/\mathrm{yr}$, a residual gas density comparable to the $10\, \mathrm{TeV}$ benchmark is required.

We should again note that kinematic, geometrical, and topological selections may suppress the surviving background, giving $\epsilon, \epsilon'<1$ and allowing operation at a higher residual-gas density.

\bibliography{biblio}
\bibliographystyle{JHEP}

\end{document}